\documentclass[aps,prd,amsmath,floats,floatfix, twocolumn,
superscriptaddress,nofootinbib,showpacs]{revtex4-1}

\usepackage[T1]{fontenc}
\usepackage[utf8]{inputenc}
\usepackage{lmodern}
\usepackage{tensor}
\usepackage{verbatim}
\usepackage{siunitx}
\usepackage[caption=false]{subfig}
\usepackage{wasysym}
\usepackage[english]{babel}
\usepackage{booktabs}
\usepackage{mathrsfs}
\usepackage{multirow}

\usepackage[dvipsnames, usenames]{xcolor}
\definecolor{linkcolor}{rgb}{0.0,0.3,0.5}
\usepackage[hypertexnames=false, unicode, colorlinks=true, linkcolor=linkcolor,
citecolor=linkcolor, filecolor=linkcolor,urlcolor=linkcolor,
pdfusetitle]{hyperref}

\usepackage[all]{hypcap}
\usepackage{graphicx}
\usepackage{xspace}
\usepackage{amssymb}
\usepackage[normalem]{ulem} 
\usepackage{bm} 
\usepackage{enumitem,amssymb}
\usepackage{mathtools} 

\usepackage{microtype}

\usepackage[english]{babel}
\usepackage{blindtext}
\usepackage{tikz}
\usetikzlibrary{decorations.pathmorphing}
\usetikzlibrary{decorations.markings}
\usepackage{orcidlink}

\begin{document}

\title{Resonant mode excitations in subsolar-mass neutron star binaries}
\author{Zhiqiang Miao\orcidlink{0000-0003-1197-3329}}
\email{zq_miao@sjtu.edu.cn}
\affiliation{Tsung-Dao Lee Institute, Shanghai Jiao Tong University, Shanghai, 1 Lisuo Road, 201210, China}

\author{Dong Lai\orcidlink{0000-0002-1934-6250}}
\affiliation{Tsung-Dao Lee Institute, Shanghai Jiao Tong University, Shanghai, 1 Lisuo Road, 201210, China}
\affiliation{Department of Astronomy, Cornell Center for Astrophysics and Planetary Science, Cornell University, Ithaca, NY 14853, USA}

\date{\today}
\begin{abstract}
Recent gravitational-wave observations have provided tentative evidence for binary mergers of subsolar-mass compact objects. 
Distinguishing the nature of these objects in future detections will require information beyond their masses.
In this work, we propose resonant excitation of $g$-modes as a diagnostic of the neutron-star nature of subsolar-mass compact objects.
Using several realistic nuclear equations of state, we calculate the core $g$-mode spectra and the gravitational-wave phase shifts induced by their resonant excitation in coalescing subsolar-mass neutron-star binaries.
We find that resonant excitation of the quadrupolar, lowest-radial-order $g$-mode can produce order-unity phase shifts, offering promising prospects for detection with LIGO A+ and next-generation experiments.
\end{abstract}

\maketitle

\section{Introduction}
Gravitational-wave observations have opened a new window onto the population and properties of compact objects. Up to the second part of the fourth observing run (O4b), the LIGO--Virgo--KAGRA (LVK) Collaboration has reported nearly 400 compact binary coalescences~\cite{LIGOScientific:2026wfs}.
Although no event has yet been confidently established to have a component mass below $1\,M_\odot$, dedicated searches for subsolar-mass compact binaries have continued with increasing sensitivity~\cite{LIGOScientific:2021job,LVK:2022ydq,Nitz:2022ltl,Kacanja:2026byy,LIGOScientific:2026wxz,LIGOScientific:2026kef,Kacanja:2026nwi}. Several candidates have been reported~\cite{Prunier:2023uoo,Morras:2023jvb,LVK:2025S250818k,LVK:2025S251112cm}, but none has reached sufficient statistical significance to establish a detection. 

The prospect of discovering such systems raises the question of how the nature of binary components could be identified.
Subsolar-mass black holes (BHs) would be compelling candidates for a primordial origin~\cite{Green:2020jor}, but mass alone cannot distinguish them from neutron stars (NSs).
Conventional core-collapse supernovae predict a minimum NS birth mass of approximately $1.17\,M_\odot$~\cite{Suwa:2018uni}, whereas cold stable NSs can theoretically exist with masses as low as $\sim0.1\,M_\odot$~\cite{Haensel:2002cia}.
This gap may be bridged by unusual formation pathways, such as gravitational fragmentation in neutron-rich collapsar disks~\cite{Piro:2006ja,Metzger:2024ujc,Chen:2025uwd}.
The recent analysis of the central compact object in HESS J1731$-$347 with the inferred mass of $0.77^{+0.20}_{-0.17}\,M_\odot$~\cite{Doroshenko:2022nwp}, although plagued with systematic uncertainties, provides an observational hint that subsolar-mass NSs may form astrophysically.

Distinguishing these possibilities therefore requires information beyond masses. Tidal effects provide such information by probing the internal structure of the binary components. In particular, the potentially large tidal deformability of low-mass NSs, together with the possibility of tidal disruption, has motivated systematic studies of their distinguishability from subsolar-mass BHs~\cite{Crescimbeni:2024cwh,Crescimbeni:2024qrq}. Complementary signatures may arise from an unusual formation environment. For example, binaries born in collapsar disks may exhibit imprints of their interaction with the surrounding gas and their orbital motion around the central BH~\cite{Baibhav:2026iny,Baibhav:2026eff}.

In this work, we propose resonant mode excitation as an additional, cleaner diagnostic of the NS nature of subsolar-mass compact objects. The resonance occurs when the tidal driving frequency (twice the orbital frequency for the dominant quadrupolar tide) sweeps through a stellar oscillation frequency. The resulting transfer of orbital energy into the mode accelerates the inspiral and imprints a characteristic phase shift on the gravitational waveform. 
Here we focus on $g$-modes, whose restoring force is buoyancy arising from internal stratification~\cite{Reisenegger:1992}. 
Although previous studies have extensively investigated composition $g$-mode resonances and generally found limited prospects for their detection in canonical-mass NSs~\cite{Lai:1993di,Xu:2017hqo,Lozano:2022qsm,Sun:2025zpj,Gao:2025aqo,Counsell:2024pua,Gittins:2024oeh,Zhong:2026itq,Morales-Zapien:2026rox,Sun:2026agt,Gittins:2026ntx}, subsolar-mass stars offer a more favorable regime. Assuming fixed mode frequency and dimensionless tidal overlap, the leading-order resonant phase shift in an equal-mass binary scales as $|\delta\phi|\propto R^2/M^4$, suggesting a substantial enhancement toward lower masses. For a fiducial $0.5\,M_\odot+0.5\,M_\odot$ binary, we find that resonant excitation of the lowest-radial-order $g$-mode in cold NSs can induce order-unity phase shifts across a variety of equations of state (EOS), large enough to be resolved at LIGO A+ sensitivity. These phase shifts can be further enhanced by finite-temperature effects if NSs formed in collapsar disks merge before they have fully cooled.

Throughout this work we use geometrized units $G = c = 1$.

\section{Resonant mode excitation and waveform signature}
For a nonrotating star in a quasi-circular binary, a tidal harmonic with azimuthal number $m$ drives the star at angular frequency $m\Omega$, where $\Omega$ is the orbital angular frequency. A resonance occurs when $\Omega=\Omega_r$, with $\Omega_r$ given by
\begin{equation}
 m\Omega_r=\omega_{aR}\,,
\end{equation}
where $\omega_a = \omega_{aR}-i\gamma_a$ is the complex frequency of mode $a$.
For the dominant quadrupolar tide, $\ell=m=2$, the resonant gravitational-wave frequency is $f_a = \omega_{aR}/(2\pi)$.

The resonance transfers orbital energy into the stellar mode, accelerating the inspiral and changing the accumulated orbital phase. Since the resonance duration is short compared with the orbital decay timescale, the orbital frequency and gravitational-wave luminosity can be evaluated at resonance. The resulting gravitaional-wave phase shift is approximately~\cite{Lai:1993di}
\begin{equation}
 \delta\phi_{a}
 \simeq\frac{2\Omega_r\Delta E_a}
 {\dot E_{\rm orb}},
 \label{eq:orbital_phase_shift}
\end{equation}
where $\Delta E_a>0$ is the energy deposited into the mode and $|\dot E_{\rm orb}|$ is the gravitational-wave luminosity.

In Ref.~\cite{Miao:2025utd}, we developed a relativistic calculation of the energy deposited into a stellar mode during resonance. For the quadrupolar $m=2$ tidal harmonic, using the leading-order orbital tidal field, the result is
\begin{equation}
 \Delta E_{a,22}
 \simeq
 \frac{45\pi}{16}
 \frac{\gamma_a}{\omega_{aR}^4}
 \left(\frac{M'}{D_r^3}\right)^2
 \frac{1}{2\dot\Omega_r},
 \label{eq:resonant_energy_gamma}
\end{equation}
where $M'$ is the companion mass, $D_r$ is the orbital separation at resonance, $\omega_{aR}=2\Omega_r$ and $\dot\Omega$ is $d\Omega/dt$ evaluated at resonance.
The conjugate $m=-2$ harmonic contributes equally, so the energy transferred into the quadrupolar mode pair of one star is
\begin{equation}
 \Delta E_a
 =2\Delta E_{a,22}
 \simeq
 \frac{45\pi}{16}
 \frac{\gamma_a}{\omega_{aR}^4}
 \left(\frac{M'}{D_r^3}\right)^2
 \frac{1}{\dot\Omega_r},
 \label{eq:resonant_energy_pair}
\end{equation}

It is useful to introduce the relativistic tidal overlap integral (for $\ell =2$)~\cite{Zhong:2026itq},
\begin{equation}
 Q_a^2
 \equiv
 \frac{75}{4\pi}
 \frac{\gamma_a}{MR^2\omega_{aR}^4},
 \label{eq:relativistic_overlap}
\end{equation}
which recovers the usual dimensionless tidal overlap in the Newtonian limit. Substituting this definition into Eq.~\eqref{eq:resonant_energy_pair} gives
\begin{equation}
 \Delta E_a
 \simeq
 \frac{3\pi^2}{20}
 MR^2Q_a^2
 \left(\frac{M'}{D_r^3}\right)^2
 \frac{1}{\dot\Omega_r}.
\end{equation}
This agrees with the Newtonian expression~\cite{Lai:1993di}, except that $\gamma_a$ in Eq.~(\ref{eq:relativistic_overlap}) can be computed precisely in the full relativistic NS model.
At leading order, the orbital energy loss and frequency evolution are
\begin{align}
 \dot E_{\rm orb}
 &=-\frac{32}{5}\eta^2(M_{\rm tot}\Omega)^{10/3},
 \\
 \dot\Omega
 &=\frac{96}{5}\eta M_{\rm tot}^{5/3}\Omega^{11/3},
\end{align}
where $M_{\rm tot}=M+M'$ and $\eta=MM'/M_{\rm tot}^2$. Using these expressions together with $D_r^3=M_{\rm tot}/\Omega_r^2$, we obtain
\begin{align}
 \delta\phi_a
 &=-\frac{5\pi^2}{512}
 \frac{|Q_a|^2}{q(1+q)}
 \frac{R^2}{M^4\omega_{aR}^2}\nonumber\\
 &=-6.2 \frac{2}{q(1+q)}
\left(\frac{Q_a}{10^{-3}}\right)^2
\left(\frac{f_a}{100\,\rm{Hz}}\right)^{-2}
M_{0.5}^{-4}
R_{13}^2\,,
 \label{eq:resonant_gw_phase}
\end{align}
where $q=M'/M$, $M_{0.5}=M/(0.5M_\odot)$, and $R_{13}=R/(13\,\rm{km})$.

Accounting for the excitation in both stars, the total phase correction to the binary GW waveform $h(f)=\mathcal{A}e^{i\Phi(f)}$ can be written as~\cite{Yu:2017cxe}
\begin{equation}\label{eq:phase-corr}
    \begin{aligned}
        \delta \Phi(f) &=  \sum_{i=1,2}\delta\phi_i \left(1-\frac{f}{f_i}\right)\Theta(f-f_i) 
    \end{aligned}
\end{equation}
where $\Theta$ is the Heaviside step function, $\delta\phi_i$ is the phase shift produced by excitation of the relevant mode in star $i$, and $f_i$ is the corresponding resonance frequency.
The total phase shift and effective resonance frequency are defined by
\begin{equation}
    \delta\bar{\phi}=\sum_{i}\delta\phi_i\,,
    \qquad
    \frac{\delta\bar{\phi}}{\bar{f}}=\sum_i\frac{\delta\phi_i}{f_i}\,.
\end{equation}

\label{subsec:results}
\begin{figure}[t]
 \centering
 \includegraphics[width=\columnwidth]{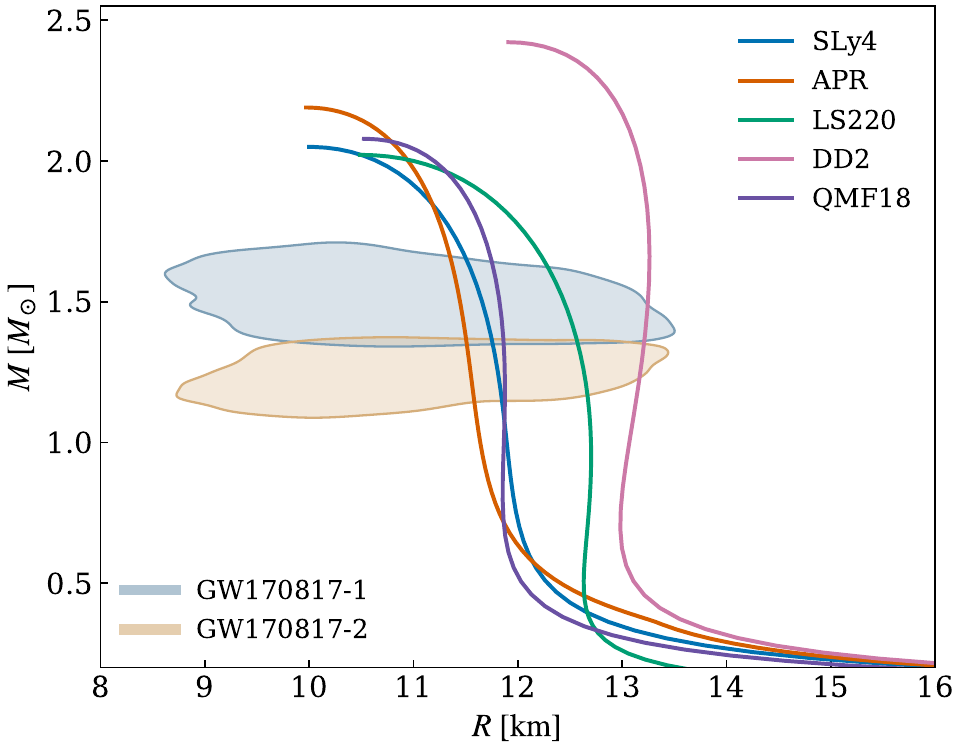}
 \caption{Mass--radius relations for the five nuclear EOSs considered in this work. The shaded regions show the 90\% credible regions for the two components of GW170817, obtained using EOS-insensitive relations~\cite{LIGOScientific:2018cki}.}
 \label{fig:mr}
\end{figure}

\section{Results}
We adopt five realistic nuclear EOSs: SLy4~\cite{Chabanat:1997un}, APR~\cite{Akmal:1998cf}, LS220~\cite{Lattimer:1991nc}, DD2~\cite{Typel:2009sy}, and QMF18~\cite{Zhu:2018ona}, spanning different descriptions of nuclear interactions and neutron-rich matter. 
Finite-temperature effects are included following Ref.~\cite{Schneider:2017tfi} for SLy4 and LS220, Ref.~\cite{Constantinou:2014hha} for APR, the HS(DD2).~\cite{Hempel:2009mc,Fischer:2013eka} for DD2, and Ref.~\cite{Han:2026jzt} for QMF18.
All five EOSs support NSs with masses above $2\,M_\odot$ and yield dimensionless tidal deformabilities $\Lambda_{1.4}<800$ for a $1.4\,M_\odot$ star, satisfying the upper bound inferred from the initial analysis of GW170817~\cite{LIGOScientific:2017vwq}. Figure~\ref{fig:mr} shows their mass--radius relations, together with the 90\% credible regions for the two components of GW170817 obtained using EOS-insensitive relations~\cite{LIGOScientific:2018cki}.

To describe the thermodynamic response of each fluid element, we specify the equation of state through the Helmholtz free-energy density $\mathcal F(T,\{n_i\})$, where $T$ is the temperature and $n_i$ is the number density of particle species $i$.
The entropy per baryon $s$ and chemical potentials $\mu_i$ are given by $n_Bs=-(\partial\mathcal F/\partial T)_{\{n_i\}}$ and $\mu_i=(\partial\mathcal F/\partial n_i)_{T,\{n_{j\ne i}\}}$, respectively, where $n_B$ is the baryon number density.
The energy density and pressure then follow as $\varepsilon=\mathcal F+Tn_Bs$ and $P=\sum_i\mu_i n_i-\mathcal F$.

We focus on $g$-modes supported by buoyancy arising from composition or thermal stratification. The strength of stratification is characterized by the relativistic Schwarzschild discriminant,
\begin{equation}
 \mathcal A
 \equiv
 \frac{1}{\varepsilon+P}\frac{dP}{dr}
 \left(\frac{1}{c_e^2}-\frac{1}{c_s^2}\right),
 \label{eq:sch_discriminant}
\end{equation}
where $c_e$ and $c_s$ are the ``equilibrium'' and adiabatic sound speeds, respectively.
For the equilibrium background, we impose beta equilibrium with vanishing neutrino chemical potentials, neglect neutrino contributions to the thermodynamics, and prescribe a thermal profile.
These conditions determine the entropy and composition along the stellar configuration, yielding an effective barotropic relation $P=P(\varepsilon)$ with $c_e^2=dP/d\varepsilon$.
During oscillations, heat exchange and composition-changing reactions are assumed to be slow compared with the oscillation period, so each fluid element evolves adiabatically with frozen particle fractions, $\Delta s=\Delta Y_i=0$, with $Y_i=n_i/n_B$ is the particle fraction of species $i$ and $\Delta$ denotes a Lagrangian perturbation.
The corresponding adiabatic sound speed is then $c_s^2=(\partial P/\partial\varepsilon)_{s,\{Y_i\}}=[n_B/(\varepsilon+P)](\partial P/\partial n_B)_{s,\{Y_i\}}$.

To isolate the core contribution to the resonant mode response, we retain stratification only at densities $n_B>0.5n_{\rm sat}=0.08\,{\rm fm^{-3}}$, while setting the lower-density envelope stably unstratified (i.e., $c_s=c_e$ or $\mathcal A=0$; see Eq.~\ref{eq:sch_discriminant}). We adopt a fiducial gravitational mass of $M=0.5\,M_\odot$ and compare cold configurations ($T_\infty=0$) with warm configurations at a uniform redshifted temperature $T_\infty=T(r)e^{\Phi(r)} = 1\,\rm{MeV}$, where $\Phi(r)$ is the background metric potential defined by $g_{tt}=-e^{2\Phi(r)}$.

\begin{figure}[t]
 \centering
 \includegraphics[width=\columnwidth]{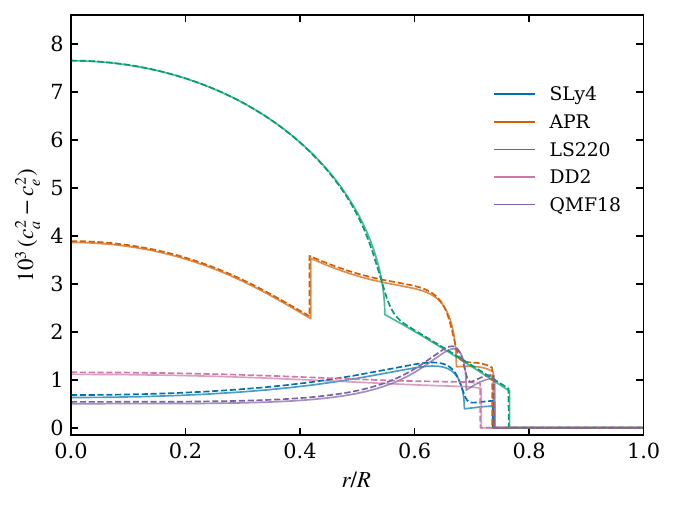}
 \caption{
 Radial profiles of $(c_s^2-c_e^2)$ for NSs with
 gravitational mass $M=0.5\,M_\odot$.
 Solid and dashed curves correspond to cold configurations
 and warm configurations with a uniform redshifted core temperature
 $T_\infty=1\,\rm{MeV}$, respectively.
 We include stratification only in the core, so
$(c_s^2-c_e^2)$ vanishes in the outer region.
 }
 \label{fig:buoyancy}
\end{figure}

Figure~\ref{fig:buoyancy} shows the radial profiles of $(c_s^2-c_e^2)$ for the cold and warm models, which are generally of order $10^{-3}$ for the EOSs considered.
Besides the abrupt cutoff at the prescribed boundary of the stratified core, several profiles exhibit rapid variations associated with the onset of muons.
These muon-related features are absent in DD2, since the adopted electron-inclusive HS(DD2) model does not include muons~\cite{Hempel:2009mc,Fischer:2013eka}.
APR also exhibits a discontinuity at $r/R\simeq0.42$, corresponding to the phase transition from low-density nucleonic matter to a neutral pion condensate at high-density~\cite{Akmal:1998cf}.
Compared with the cold configurations, the warm models generally exhibit larger values of $c_a^2-c_e^2$, indicating that thermal effects enhance the core stratification.

We calculate the first two quadrupolar core $g$-modes, denoted $g_1$ and $g_2$, following the method described in Ref.~\cite{Miao:2025utd}, and infer their relativistic tidal overlap integrals from the imaginary parts of the mode frequencies using Eq.~\eqref{eq:relativistic_overlap}.
The results are summarized in Table~\ref{tab:gmodes}.
The $g_1$ frequencies lie at approximately $100$--$200\,\mathrm{Hz}$, with tidal overlaps of order $10^{-3}$, while the $g_2$ modes have lower frequencies and substantially smaller overlaps.
Although these frequencies and overlaps are comparable to those of canonical-mass NSs, the $R^2/M^4$ scaling in Eq.~\eqref{eq:resonant_gw_phase} enhances the phase shifts at lower masses, yielding order-unity shifts for the $g_1$ resonances.

\begin{table}[t]
\centering
\setlength{\tabcolsep}{5pt}
\caption{Frequencies and relativistic tidal overlaps of quadrupolar core $g$-modes of $0.5\,M_\odot$ NS models for five different EOSs.}
\label{tab:gmodes}
\begin{tabular}{lccccc}
\toprule
EOS & $T_\infty$ & \multicolumn{2}{c}{$g_1$} & \multicolumn{2}{c}{$g_2$} \\
\cmidrule(lr){3-4}\cmidrule(lr){5-6}
 & [MeV] & $f$ [Hz] & $10^3|Q|$ & $f$ [Hz] & $10^3|Q|$ \\
\midrule
SLy4 & 0 & 153.5 & 0.391 & 82.8 & 0.019 \\
 & 1 & 161.0 & 0.438 & 87.8 & 0.020 \\
APR & 0 & 195.0 & 0.740 & 106.5 & 0.037 \\
 & 1 & 198.9 & 0.780 & 108.8 & 0.037 \\
LS220 & 0 & 186.9 & 0.626 & 121.6 & 0.186 \\
 & 1 & 187.9 & 0.643 & 122.6 & 0.189 \\
DD2 & 0 & 134.9 & 0.380 & 72.0 & 0.009 \\
 & 1 & 141.5 & 0.423 & 74.9 & 0.009 \\
QMF18 & 0 & 201.5 & 0.749 & 94.8 & 0.010 \\
 & 1 & 208.1 & 0.808 & 97.8 & 0.010 \\
\bottomrule
\end{tabular}
\end{table}

\begin{figure}[t]
 \centering
 \includegraphics[width=\columnwidth]{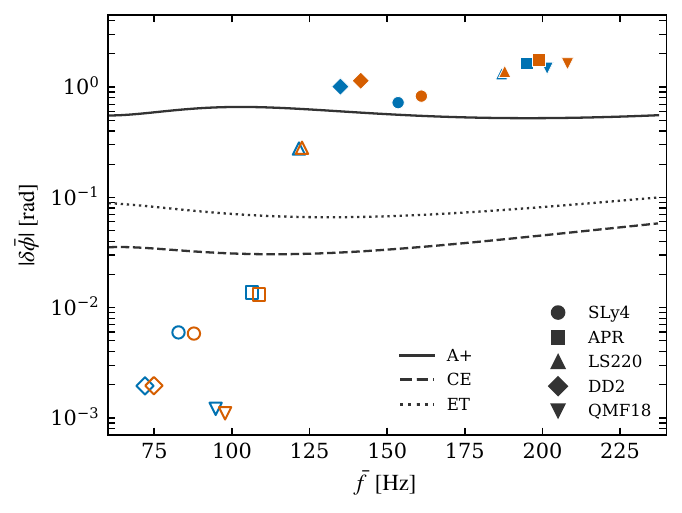}
 \caption{
 Resonance-induced gravitational-wave phase shifts versus
 resonance frequency for $0.5+0.5\,M_\odot$ binaries.
 The blue and orange markers represent cold configurations and warm configurations with $T_\infty=1\,\rm{MeV}$, respectively.
 Different marker shapes distinguish the EOSs, while filled and open markers denote $g_1$ and $g_2$ modes.
 The three curves show the marginalized $1\sigma$ Fisher uncertainties for LIGO A+, CE, and ET, assuming their designed sensitivities.
 }
 \label{fig:resonance_detectability}
\end{figure}

To forecast the measurability of these phase shifts,
we perform a Fisher analysis.
For waveform parameters $\{\theta_i\}$, the Fisher
information matrix is~\cite{Cutler:1994ys}
\begin{equation}
 \Gamma_{ij}
 =
 \left(
 \frac{\partial h}{\partial\theta_i}
 \bigg|
 \frac{\partial h}{\partial\theta_j}
 \right),
\end{equation}
where the noise-weighted inner product is
\begin{equation}
 (a|b)
 =
 4\,{\rm Re}
 \int
 \frac{\widetilde a^*(f)\widetilde b(f)}
 {S_{n}(f)}\,df,
\end{equation}
and $S_{n}(f)$ is the one-sided strain noise
power spectral density.
The corresponding root-means-square parameter uncertainties are
\begin{equation}
 \sigma_{\theta_i}
 =
 \sqrt{(\Gamma^{-1})_{ii}}.
\end{equation}
We regard a phase shift as potentially measurable when
\begin{equation}
 |\delta\bar\phi|
 \gtrsim \sigma_{\delta\bar\phi}.
 \label{eq:detectability_criterion}
\end{equation}

Our Fisher analysis follows the same setup of that in~\cite{Zhong:2026itq}, except that we adopt a nonspinning $0.5\,M_\odot+0.5\,M_\odot$ binary at a luminosity distance of $100\,\rm{Mpc}$ and replace the reduced tidal deformability $\tilde{\Lambda}=400$ with a representative subsolar-mass value of $\tilde{\Lambda}=8\times10^4$.

Figure~\ref{fig:resonance_detectability} shows the forecast detection thresholds for $|\delta\bar{\phi}|$ as a function of $\bar{f}$ for LIGO A+~\cite{LIGOAplus}, Cosmic Explorer~\cite{LIGOScientific:2016wof}, and Einstein Telescope~\cite{ETdesign}, with corresponding SNRs of $29$, $638$, and $214$, respectively.
The model predictions are also plotted for comparison.
As seen, the $g_1$ resonances produce phase shifts of $\mathcal{O}(1)\,\rm{rad}$ that can be resolved even at LIGO A+ sensitivity, although the moderate SNR for LIGO A+ means that its Fisher estimates should be interpreted as approximate forecasts.
Finite-temperature effects can enhance these phase shifts and further improve their detectability. 
In contrast, the $g_2$ resonances produce much smaller phase shifts, with only LS220 exceeding the thresholds of the next-generation detectors. 
Although thermal effects also increase the $g_2$ frequencies, their impact on the phase-shift amplitudes is model dependent and can lead to a reduction, unlike the enhancement found for $g_1$.

\section{Discussion and conclusions}
Resonant excitation of $g$-modes during NS binary inspiral transfers orbital energy into stellar oscillations, imprinting characteristic phase shifts on the gravitational waveform.
We have quantified these shifts for subsolar-mass NS binaries across several realistic nuclear EOSs and used Fisher forecasts to assess their detectability with future detectors.
The core $g_1$-mode resonances produce order-unity phase shifts, placing them within reach of the LIGO A+ for sufficiently loud events, while the $g_2$-mode generally leave much weaker signatures.

Therefore, a future detection of a subsolar-mass compact object binary could be accompanied by a search for resonant $g$-mode signatures to help identify its constituents as NSs and distinguish them from BHs. 
Such signatures may also help distinguish NSs from other exotic objects, such as quark stars~\cite{Gao:2026zwc}, if tidal deformability measurements alone are insufficient.
The weaker composition stratification in quark-star can lead to $g$-mode frequencies roughly an order of magnitude below those of NSs~\cite{Fu:2008bu}.
Our illustrative quark-star calculations also yield much smaller resonant phase shifts.~\footnote{EOSs SQM1--3 in Ref.~\cite{Lattimer:2000nx}, we obtain phase shifts of order $10^{-5}\,\rm{rad}$ for the fiducial binary, far below the detection thresholds considered here.}

We note that the absence of an observable resonance may not by itself rule out NS constituents.
Superfluidity, if present, could suppress the buoyancy associated with proton--neutron composition gradients~\cite{Andersson:2001bz,Prix:2002fk}, although stratification associated with muons is unaffected~\cite{Passamonti:2015oia,Yu:2017cxe}. Sufficiently rapid weak reactions in warm matter can also damp composition $g$-modes~\cite{Zhao:2025pgx,Counsell:2023pqp}.
These effects should be studied further. 
Nevertheless, our study demonstrates that low-mass NS mergers, if present, could serve as a clean probe of the seismology and interior physics of NSs.

\section*{Acknowledgements}
ZM is supported by the Postdoctoral Innovation Talent Support Program of CPSF (No. BX20240223) and CPSF funded project (No. 2024M761948).
\bibliographystyle{apsrev4-1}
\bibliography{references}
\end{document}